\documentclass[%
 reprint,
 amsmath,amssymb,
 aps,
]{revtex4-2}
\usepackage[utf8]{inputenc}

\usepackage{graphicx}
\usepackage{dcolumn}
\usepackage{bm}
\usepackage{subcaption}
\usepackage{amsmath}
\usepackage{siunitx}
\usepackage[utf8]{inputenc}
\DeclareUnicodeCharacter{0304}{}
\usepackage{soul} 
\usepackage[normalem]{ulem}
\usepackage{xcolor}
\usepackage{lineno}
\usepackage{enumitem}
\usepackage{etoolbox}
\usepackage{etoolbox}
\AtBeginEnvironment{table}{\nolinenumbers}
\AtBeginEnvironment{figure}{\nolinenumbers}
\AtBeginEnvironment{algorithm}{\nolinenumbers}
\AtEndEnvironment{table}{\linenumbers}
\AtEndEnvironment{figure}{\linenumbers}
\AtEndEnvironment{algorithm}{\linenumbers}
\makeatletter
\AtBeginEnvironment{subfigure}{\nolinenumbers}
\AtEndEnvironment{subfigure}{\linenumbers}
\newcommand{\dof}{\mathrm{dof}}
\makeatother
\definecolor{modblue}{RGB}{255, 255, 204} 
\sethlcolor{modblue} 
\begin{document}

\preprint{APS/123-QED}

\title{Charge-Dependent Cosmic-Ray Injection at the Knee: Constraints from LHAASO
}

\author{Xu-Lin Dong}
\affiliation{College of Physics, Hebei Normal University, Shijiazhuang, 050024 Hebei, China}
\affiliation{State Key Laboratory of Particle Astrophysics, Institute of High Energy Physics, Chinese Academy of Sciences, Beijing 100049, China}  

\author{Pei-Pei Zhang}
\affiliation{School of Intelligence and Information Engineering, Tangshan University, Tangshan, 063000 Hebei, China}
\affiliation{State Key Laboratory of Particle Astrophysics, Institute of High Energy Physics, Chinese Academy of Sciences, Beijing 100049, China}
\affiliation{The Key Laboratory of Cosmic Rays, Xizang University, Ministry of Education, Lhasa 850000, Tibet, China}

\author{Qi-Ling Chen}
\affiliation{College of Physics, Sichuan University, Chengdu 610064, Sichuan Province, China}
\affiliation{State Key Laboratory of Particle Astrophysics, Institute of High Energy Physics, Chinese Academy of Sciences, Beijing 100049, China}

\author{Shu-Wang Cui}\email{cuisw@hebtu.edu.cn}
\affiliation{College of Physics, Hebei Normal University, Shijiazhuang, 050024 Hebei, China}
\affiliation{TIANFU Cosmic Ray Research Center, Chengdu, 610101 Sichuan, China}

\author{Yi-Qing Guo}\email{guoyq@ihep.ac.cn}
\affiliation{State Key Laboratory of Particle Astrophysics, Institute of High Energy Physics, Chinese Academy of Sciences, Beijing 100049, China}  
\affiliation{University of Chinese Academy of Sciences, Shijingshan District Beijing 100049, China}
\affiliation{TIANFU Cosmic Ray Research Center, Chengdu, 610101 Sichuan, China}

\begin{abstract}

Diffusive shock acceleration predicts identical injection indices for all nuclei at a given rigidity, yet the element-resolved spectra from $10~\mathrm{GeV}/n$ to $10~\mathrm{TeV}/n$, inverted through a propagation model, yield indices that increase approximately linearly with charge: $(4.6\pm0.9)\times10^{-3}$ from AMS-02 and $(2.8\pm0.5)\times10^{-3}$ from DAMPE. Above about $10~\mathrm{TeV}/n$ no element-resolved data exist, leaving open whether the dependence persists into the knee. Using the LHAASO proton, helium and all-particle spectra between 0.3 and 30 PeV, we compare two forms of the heavy-element injection index: (i) a single index for C through Fe, and (ii) a linear dependence on charge, $\gamma=\gamma_{0}+kZ$. 
In both cases the index is fixed by the all-particle spectrum alone, and the mean logarithmic mass $\langle\ln A\rangle$ enters no fit, making it a blind test.
The two descriptions are indistinguishable on the all-particle spectrum ($\Delta\chi^{2}=0.8$--$2.6$ in three hadronic interaction models), whereas their ⟨ln A⟩ predictions separate significantly above 5 PeV: the charge-dependent form predicts a lower ⟨ln A⟩ and reduces $\chi^{2}_{\langle\ln A\rangle}$ by $83$--$128$ (from $156$–$213$ to $73$–$86$). Letting the heavy elements follow helium exactly ($k=0$) is excluded at$\Delta\chi^{2}\ge 87$. Within our propagation model, we obtain $k=(2.7\pm0.1\pm0.2)\times10^{-3}$, consistent with the DAMPE inference and $2.1\sigma$ below the AMS-02 one; k varies by $9\%$ across the three hadronic models. The charge dependence of the injection spectrum therefore persists in the knee region.

\end{abstract}

\maketitle

\section{\label{sec:level1}Introduction}
Determining the origin of Galactic cosmic rays (GCRs) and their maximum acceleration energy has long been a central problem in cosmic-ray research\cite{2020PhR...872....1B} . It is currently the prevailing view that supernova remnants (SNRs) supply the bulk of the Galactic cosmic rays below the knee through diffusive shock acceleration (DSA) \cite{1988REVIEWS, drury1983introduction, dorman2006cosmic}. However, the recent LHAASO detection of PeV gamma rays from the terminal region of the microquasar SS~433 provides strong evidence that the jets of such binary systems are important Galactic PeVatrons \citep{2025NSRev..12af496L}. More importantly, precise LHAASO measurements of the cosmic-ray proton and helium spectra reveal a new hardening feature below the knee, between a few hundred $\mathrm{TeV}/n$ and $4~\mathrm{PeV}/n$ \citep{2026PhRvL.136l1001C,2025arXiv250514447T}. The Galactic spectrum therefore appears to require at least one component in addition to the SNR population (hereafter Type-A sources). The candidate source types identified so far include microquasars and massive star clusters, which we treat below as a single class (Type-B sources). The question addressed in this work is what their injection spectra must be in order to reproduce the measurements available in the knee region.

In idealized shock acceleration theory, the injection spectral index $\gamma$ of all nuclear species should be identical at the same rigidity $R$ as the cosmic rays escape the source region \cite{1988REVIEWS, drury1983introduction, dorman2006cosmic}. In recent years, however, precise measurements of individual element spectra between $10~\mathrm{GeV}/n$ and $10~\mathrm{TeV}/n$ by AMS-02, DAMPE and other experiments, a range generally thought to be dominated by SNRs, have shown, once interpreted through propagation models, that the inferred injection spectral indices are not identical \cite{Silver:2024ero,Niu:2021qjg,pan2023injection}. For elements with $Z\ge2$, the injection spectral index increases approximately linearly with charge, $\gamma=\gamma_{0}+kZ$, with $k=(4.6\pm0.9)\times10^{-3}$ inferred from AMS-02 data and $(2.8\pm0.5)\times10^{-3}$ from DAMPE data \citep{2026PhRvD.114d3028D}.
Above about $10~\mathrm{TeV}/n$, by contrast, element-resolved measurements are no longer available, and the only data are the proton, helium and all-particle spectra together with the mean logarithmic mass $\langle\ln A\rangle$. Whether this charge dependence persists into the $\mathrm{PeV}$ region, and whether its slope is independent of energy, therefore remains unknown. Addressing this question is important both for understanding how cosmic rays are accelerated and for identifying the acceleration mechanism of the new source class.

Using the precise LHAASO measurements of the proton, helium and all-particle spectra, we compare two descriptions of the injection spectral index of the heavy elements: (i) a single index $\gamma_{U}$ common to all elements from C to Fe, and (ii) an index $\gamma_{Z}$ that depends linearly on charge number, $\gamma_{Z}=\gamma_{0}+kZ$. In both cases the elemental abundances are taken from the same set of values and kept fixed throughout, and the index is fixed by the all-particle spectrum alone and is not left free; $\langle\ln A\rangle$ is retained as an independent check and enters no fit. All fits are repeated separately under the three hadronic interaction models \mbox{QGSJET-II-04}, \mbox{EPOS-LHC} and \mbox{SIBYLL 2.3d}. The two descriptions are found to be indistinguishable in the all-particle spectrum, whereas above about $5~\mathrm{PeV}$ the charge-dependent form reduces $\chi^{2}_{\langle\ln A\rangle}$ substantially. The slope inferred in this way agrees with the low-energy determination from DAMPE, indicating that the charge dependence of the injection spectrum persists near the knee region. Finally, we predict the iron spectrum near the knee under both descriptions, in the expectation that future precise measurements by LHAASO will discriminate between them (Fig.~\ref{fig:fe}). The paper is organized as follows. Section~\ref{sec:model} describes the source terms, the propagation setup, the data selection and the fitting procedure;Section~\ref{sec:results} presents the results; Section~\ref{sec:discussion} is devoted to discussion; and Section~\ref{sec:conclusion} gives the conclusions and outlook.

\section{MODEL AND METHODOLOGY}
\label{sec:model}
In the following, a quantitative description of the CR propagation process is provided. The propagation of CRs can be represented mathematically by the following partial differential equation\cite{maurin2002galactic}
\begin{equation}
\begin{split}
\frac{\partial\Psi(\bm{r},p,t)}{\partial t} = Q(\vec{r},p,t)+\vec{\nabla}\cdot(D_{xx}\vec{\nabla}\Psi-\vec{V}_{c}\Psi)+ \\
\frac{\partial}{\partial p}[p^{2}D_{pp}\frac{\partial}{\partial p}\frac{\Psi}{p^{2}}]-\frac{\partial}{\partial p}[\dot{p}\Psi-\frac{p}{3}(\vec{\nabla}\cdot\vec{V}_{c})\Psi]-\frac{\psi}{\tau_{f}}-\frac{\psi}{\tau_{r}},
\end{split}
\end{equation}
where $\Psi(\vec{r},p,t)$ denotes the cosmic-ray density, which is a function of position vector ($\vec{r}$), particle momentum ($p$), and time ($t$). $Q(\vec{r},p,t)$ describes the distribution of sources, $D_{xx}$ is defined as the spatial diffusion coefficient, $\vec{V}_{c}$ represents the convection velocity, $D_{pp}$ is the momentum diffusion coefficient accounting for the reacceleration process, $\dot{p}$, $\tau_{f}$ and $\tau_{r}$ are the momentum loss rate, the fragmentation timescale, and the radioactive decay timescale, respectively. 

{\nolinenumbers
\begin{table}[]
\caption{\label{tab:table1}Propagation model parameters.}
\begin{ruledtabular}
\begin{tabular}{cccccccccccccccc}
$D_0$ &$\delta_0$&$\quad N_m$&$\quad\xi$&$\quad n$&$\quad v_a$\footnotemark[1]&$\quad z_0$&$r_0$\ \\
$[\mathrm{cm}^{2}\mathrm{s}^{-1}]$&&&&&$[\mathrm{km~s}^{-1}]$&$[\mathrm{kpc}]$&$[\mathrm{kpc}]$\\ \hline
 $4.8\times10^{28}$&0.65&0.2&0.082&4.0&6&5&20 \\
\end{tabular}
\end{ruledtabular}
\footnotetext[1]{$v_a$ is the Alfvén velocity.}
\end{table}

\begin{table*}[!htb]
\caption{\label{tab:table2}
Spectral injection parameters for the QGSJET-II-04 model$^{c}$. The two
Type-B blocks differ only in the treatment of the C--Fe injection indices ---
$\gamma=\gamma_{\rm He}+k(Z-2)$ in one case and $\gamma=\gamma_{\rm U}$ in the
other --- while the H and He entries are identical in both$^{e}$. The indices
are quoted to two decimals, the anchors actually used in the fits being
$\gamma_{\rm p}=2.160$, $\gamma_{\rm He}=2.105$ and $\gamma_{\rm U}=2.14$.}
\begin{ruledtabular}
\begin{tabular}{l c cc cc cc}
& Abundance$^{a}$ & \multicolumn{2}{c}{Type-A} & \multicolumn{2}{c}{Type-B, $\gamma=\gamma_{\rm He}+k(Z-2)$} & \multicolumn{2}{c}{Type-B, $\gamma=\gamma_{\rm U}$} \\
\cline{3-4} \cline{5-6} \cline{7-8}
& & Normalization$^{b}$ & $\gamma$ & Normalization$^{b}$ & $\gamma^{d}$ & Normalization$^{b}$ & $\gamma^{d}$ \\
\hline
H  & $1.31\times10^{6}$ & $4.28\times10^{-2}$ & 2.34 & $3.30\times10^{-3}$ & 2.16 & $3.30\times10^{-3}$ & 2.16 \\
He & 72600              & $2.37\times10^{-3}$ & 2.22 & $1.83\times10^{-4}$ & 2.10 & $1.83\times10^{-4}$ & 2.10 \\
C  & 2830               & $9.25\times10^{-5}$ & 2.23 & $7.13\times10^{-6}$ & 2.12 & $7.13\times10^{-6}$ & 2.14 \\
O  & 3710               & $1.21\times10^{-4}$ & 2.27 & $9.35\times10^{-6}$ & 2.12 & $9.35\times10^{-6}$ & 2.14 \\
Ne & 562                & $1.84\times10^{-5}$ & 2.24 & $1.42\times10^{-6}$ & 2.13 & $1.42\times10^{-6}$ & 2.14 \\
Mg & 830                & $2.71\times10^{-5}$ & 2.31 & $2.09\times10^{-6}$ & 2.13 & $2.09\times10^{-6}$ & 2.14 \\
Si & 787                & $2.57\times10^{-5}$ & 2.31 & $1.98\times10^{-6}$ & 2.14 & $1.98\times10^{-6}$ & 2.14 \\
Fe & 780                & $2.55\times10^{-5}$ & 2.30 & $1.97\times10^{-6}$ & 2.17 & $1.97\times10^{-6}$ & 2.14 \\
\end{tabular}
\end{ruledtabular}
\vspace{4pt}
\begin{ruledtabular}
\begin{tabular}{l cccc}
\multicolumn{5}{l}{\emph{Type-B proton and helium parameters for the three interaction models}$^{f}$}\\
Model & $\gamma_{\rm p}$ & $N_{\rm p}$ & $\gamma_{\rm He}$ & $\gamma_{\rm He}-\gamma_{\rm p}$ \\
\hline
QGSJET-II-04 & 2.16  & $3.30\times10^{-3}$ & 2.105 & $-0.055$ \\
EPOS-LHC     & 2.10  & $2.21\times10^{-3}$ & 2.051 & $-0.049$ \\
SIBYLL 2.3d  & 2.08  & $1.75\times10^{-3}$ & 2.013 & $-0.067$ \\
\end{tabular}
\end{ruledtabular}
\begin{flushleft}
$^{a}$Abundances are those of the DRAGON default set, adjusted according to the
AMS-02 and DAMPE data, and are held fixed throughout this work.\\[2pt]
$^{b}$Units of $\mathrm{GeV}^{-1}\mathrm{m}^{-2}\mathrm{s}^{-1}\mathrm{sr}^{-1}$;
the normalization refers to an injection energy of 100~GeV. Within each Type-B
block the C--Fe normalizations follow from the abundances, the constant being
$2.52\times10^{-9}$.\\[2pt]
$^{c}$Cutoff magnetic rigidities: Type-A sources, $R_{\rm cut,A}=35$~TV with
$\alpha_A=0.5$ ($R_{\rm cut,A,Fe}=20$~TV, $\alpha_{A,\rm Fe}=1$);
Type-B sources, $R_{\rm cut,B}=4.6$~PV with a standard exponential cutoff
($\alpha_B=1$). The EPOS-LHC and SIBYLL 2.3d models use the same abundances
and $R_{\rm cut,B}=4.6$ and $4.3$~PV respectively.\\[2pt]
$^{d}$The C--Fe injection indices are $\gamma_{\rm He}+k(Z-2)$ in the slope
block and $\gamma_{\rm U}$ in the uniform block, with $k$ and
$\gamma_{\rm U}-\gamma_{\rm He}$ taken from Table~\ref{tab:table3}. They are
therefore not reproduced by adding the tabulated two-decimal entries.\\[2pt]
$^{e}$The injection indices of Type-A sources are those obtained in the
calibration step and are common to both Type-B blocks.\\[2pt]
$^{f}$The QGSJET-II-04 row repeats the values of the table above. For the
C--Fe elements the indices of both Type-B blocks follow from $\gamma_{\rm He}$
together with $k$ and $\gamma_{\rm U}-\gamma_{\rm He}$ (Table~\ref{tab:table3}),
and the normalizations from the abundances, so only $\gamma_{\rm p}$,
$N_{\rm p}$ and $\gamma_{\rm He}$ need to be given for the other two models.
\end{flushleft}
\end{table*}


\subsection{Source Injection}
The source term $Q(\vec{r},p,t)$ describes where CRs are injected in the Galaxy and with what spectrum. In this work, we consider two source components: Type-A sources, and Type-B sources. Type-A sources represent the conventional Galactic CR population, with acceleration limits of several hundred TeV per nucleon, as expected for typical supernova remnants. Type-B sources describe a higher-energy Galactic population capable of accelerating particles up to several PeV per nucleon. Recent LHAASO observations suggest that sources such as microquasars may reach this energy range \citep{2025NSRev..12af496L,2025arXiv251216638T}. The Type-A and Type-B source populations are treated as steady-state continuous source distributions.

In the steady-state approximation, the source term of each Galactic source population can be factorized into a spatial distribution and an injection spectrum,
\begin{equation}
Q_i(\vec{r},p)=f_i(r,z)q(R),
\end{equation}
where $i=A,B$, $f_i(r,z)$ gives the Galactic spatial distribution of the corresponding source population, and $q(R)$ describes its rigidity-dependent injection spectrum. The spatial distribution of Type-A sources is approximated by that of supernova remnants \citep{1996A&AS..120C.437C},
\begin{equation}
f_{A}(r,z)=
\left(\frac{r}{r_\odot}\right)^{1.25}
\exp\left[-\frac{3.87(r-r_\odot)}{r_\odot}\right]
\exp\left(-\frac{|z|}{z_s}\right),
\end{equation}
where $r_{\odot}=\SI{8.5}{kpc}$ and $z_s=\SI{0.2}{kpc}$. The spatial distribution of Type-B sources—the collective population of microquasars and massive star clusters—is approximated by that of X-ray binaries \citep{2026ApJ...997..163Y},
\begin{equation}
f_{B}(r,z)=
\frac{
\exp \left(-a\frac{r}{r_{\odot}}\right)
+B\exp \left(-b\frac{r^2}{r_{\odot}^2}\right)
}{
\exp(-a)+B\exp(-b)
}
\exp\left(-\frac{|z|}{z_s}\right),
\end{equation}
where $a=2.67\pm0.21$, $b=39.33\pm3.88$, and $B=9.74\pm1.99$.
 Since only a handful of massive star clusters have been established as cosmic-ray accelerators and their Galactic distribution is not yet well constrained; the X-ray binary distribution, dominated by microquasars, thus serves as a representative template for the whole population.

For both Type-A and Type-B sources, the abundances are taken from the default settings of the DRAGON code, with the adjustments required by the AMS-02 and DAMPE data. These abundances are kept fixed throughout this work, so that the comparison performed in Sec. III reflects the shape of the injection spectra alone.
The injection spectra of the elements are parametrized with a cutoff of variable sharpness,
\begin{equation}
q(R)\propto R^{-\gamma } \cdot \exp \left [-\left (  \frac{R}{R_c} \right )^{\alpha}  \right ] 
\end{equation}
Here, $R_c$ is the cutoff rigidity, $\alpha$ is the sub-exponential index and $\gamma$ is the injection spectral index.
Type-A sources use a smoothed cutoff and Type-B sources a standard exponential one ($\alpha_B = 1$); the corresponding cutoff parameters are listed in Table II.

The heavy-element injection spectra of Type-A sources are determined element by element from the precise low-energy spectra measured by AMS-02 and DAMPE.
For the injection indices of the heavy elements, C through Fe, we consider two descriptions:

(i) Uniform index (U): all elements from C to Fe share a single injection spectral index, $\gamma(Z) = \gamma_U$.
(ii) Linear charge dependence (CD): the injection spectral index is taken to vary linearly with charge number, $\gamma(Z) = \gamma_{0} + kZ$. Since helium is placed on the same line, this relation is recast as $\gamma(Z) = \gamma_{He} + k(Z-2)$, where the best-fit injection index of helium, $\gamma_{He}$, is determined independently from the LHAASO helium spectrum and serves as the anchor of the line at Z = 2, while the slope k is obtained from a fit to the all-particle spectrum.

In both cases the heavy-element abundances of Type-B sources relative to hydrogen are taken from the same set of values and kept fixed throughout, so that the difference between U and CD arises from the spectral shape alone. Each prescription contains a single free parameter ($\gamma_{U}$ or $k$) and is fitted to the same data with the same number of degrees of freedom, so their $\chi^{2}$ values can be compared directly; the difference $\Delta\chi^{2}$ is the test statistic for the spectral-shape hypothesis.
Throughout, index offsets are quoted relative to the helium index of Type-B sources unless stated otherwise.
{
\nolinenumbers 

\begin{figure}

    \centering
    \includegraphics[width=1\linewidth]{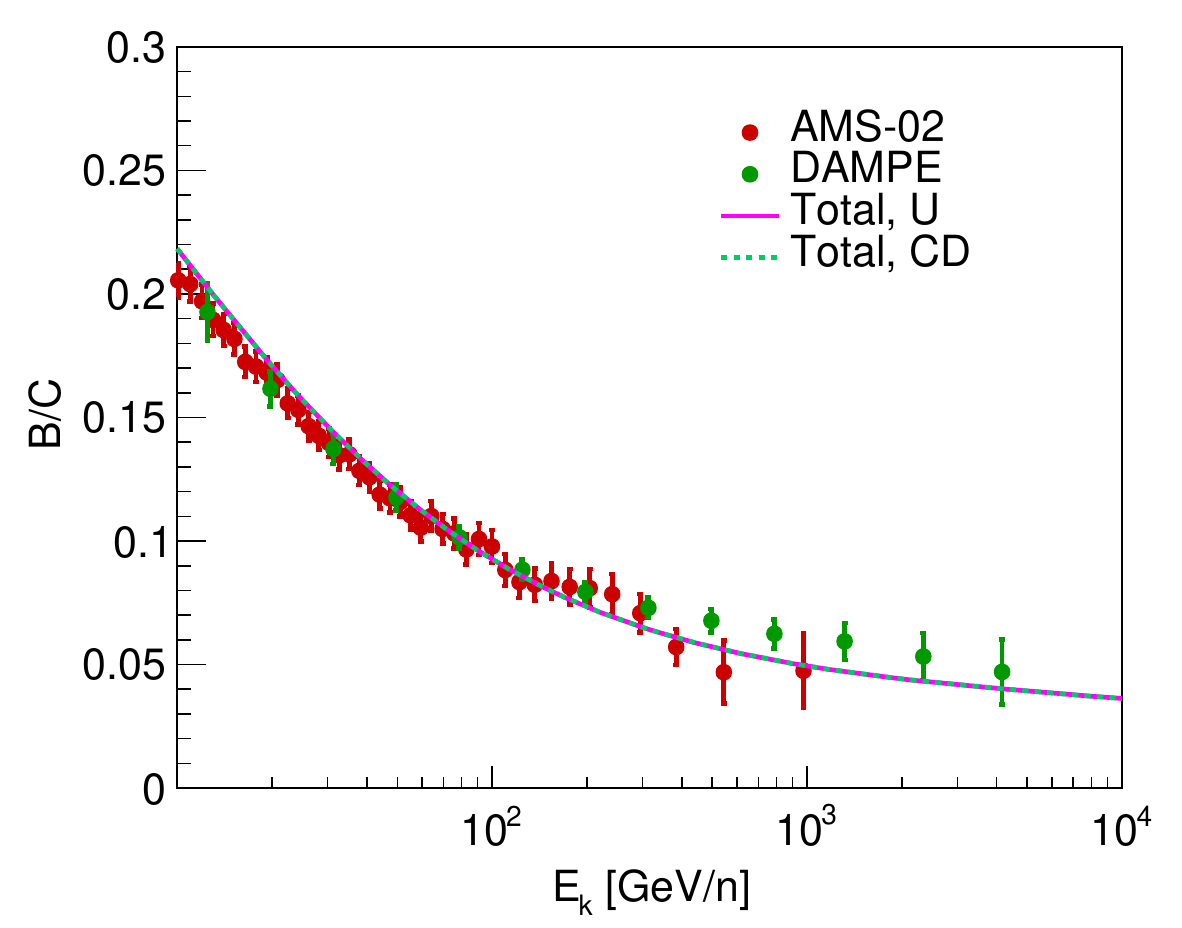}
    \caption{The B/C ratio compared with the AMS-02 \cite{aguilar2021alpha} (red points) and DAMPE \cite{DAMPE:2022jgy} (green points) measurements. The cyan dashed and magenta solid curves are the predictions of the (U) and (CD) descriptions; the two are nearly indistinguishable, because they differ only in the C–Fe injection indices of Type-B sources, which contribute at most $5\%$ of the flux at these energies. The reduced $\chi^2$ is quoted in the panel. }
    \label{fig:bc}
\end{figure}

\begin{figure*}[]  
    \centering
    \begin{subfigure}[t]{0.45\textwidth}  
        \centering
        \includegraphics[
            width=\linewidth,
            height=6.6cm,                  
            keepaspectratio,             
            bb=0 0 500 400,              
            draft=false                  
        ]{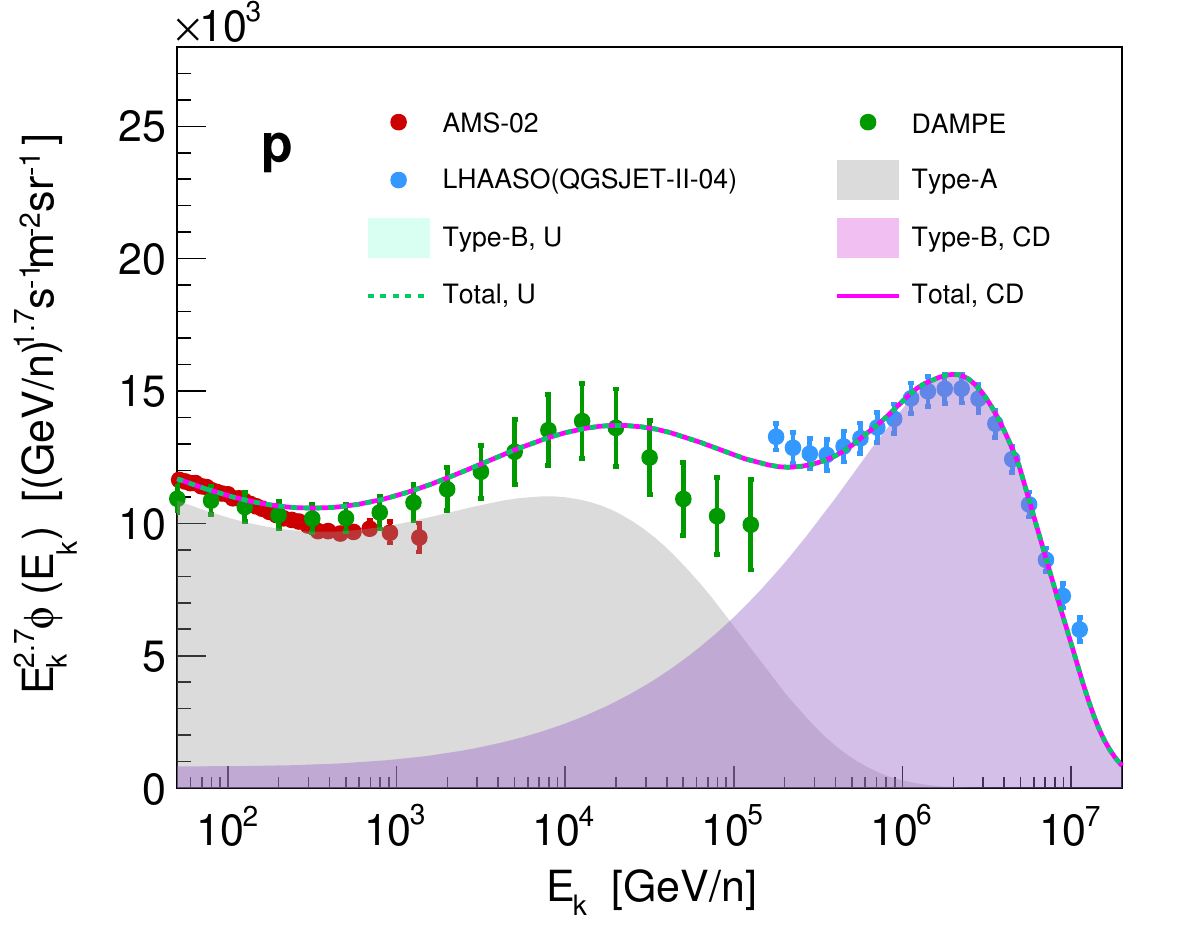}
        \label{fig:p}
    \end{subfigure}
    \hfill
    \begin{subfigure}[t]{0.45\textwidth}
        \centering
        \includegraphics[
            width=\linewidth,
            height=6.6cm,                  
            bb=0 0 500 400,              
        ]{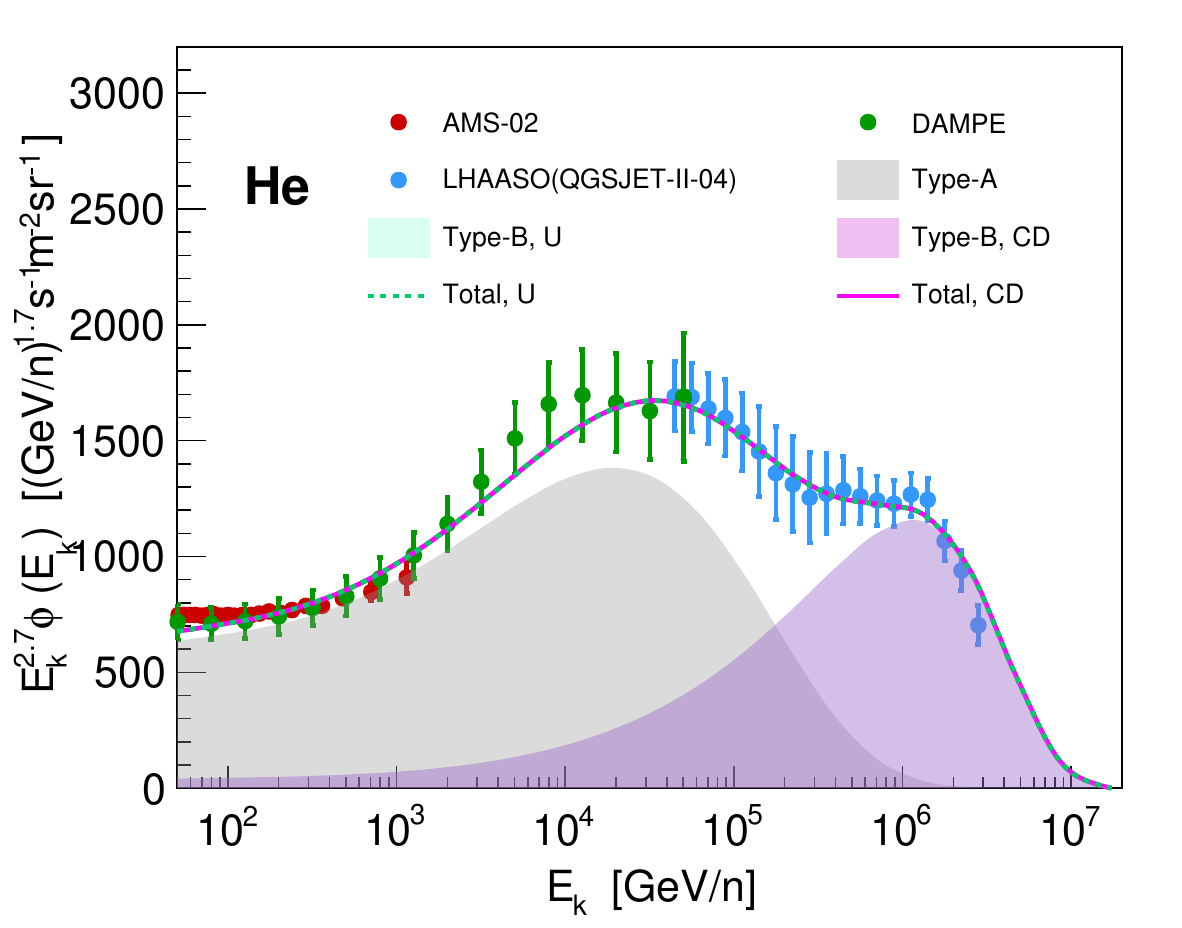}
        \label{fig:he}
    \end{subfigure}
    
\caption{(a) Proton and (b) helium spectra. Red, green and blue points denote the AMS-02\cite{aguilar2021alpha}, DAMPE\cite{2026Natur.653...52D}, and LHAASO (QGSJET-II-04)\cite{2026PhRvL.136l1001C,2024PhRvL.132m1002C} measurements, respectively. The grey band is the contribution of Type-A sources and the cyan band that of Type-B sources. Because neither description of the heavy-element injection index affects the proton or helium index of Type-B sources, because neither description of the heavy-element injection index affects the proton or helium index of Type-B sources, the two descriptions give identical proton and helium spectra, and the two total curves lie on top of each other.
The model curves are for QGSJET-II-04.
}
    \label{fig:phe}  
\end{figure*}

\linenumbers} 

\subsection{Spatial Diffusion}
Charged CR particles are scattered by turbulent magnetic fields during propagation, and their transport is generally described as a diffusion process. The diffusion coefficient $D_{xx}$ characterizes the efficiency of this spatial transport. In conventional CR propagation models, $D_{xx}$ is usually assumed to be spatially homogeneous and to depend only on particle rigidity. However, observations of extended emission around CR sources by HAWC \citep{abeysekara2017extended} and LHAASO \citep{aharonian2021extended} suggest that diffusion in source environments can be much slower than that in the average interstellar medium (ISM). This motivates the use of spatially dependent propagation (SDP) models, in which the diffusion coefficient varies with position and is correlated with the Galactic source distribution.

The SDP model adopted in this work follows the framework developed and applied in previous studies to describe Galactic CR spectral anomalies, large-scale anisotropy, and diffuse gamma-ray emission; see \citep{yao2024common,2024arXiv241209016D,PhysRevD.109.063027,2026JCAP...07..050Q,2020FrPhy..1524601Y,2019SCPMA..6249511Y,2017PhRvD..95h3007Y,2026PhRvD.113l3037Y} for more details. In this framework, the diffusion region is divided into inner and outer zones. The diffusion coefficient in the inner zone is anticorrelated with the source distribution, while that in the outer zone follows the conventional spatially independent form. Mathematically, the diffusion coefficient is parameterized as\cite{2016ApJ...819...54G,PhysRevD.97.063008}
\begin{equation}
D_{xx}(r,z,R)=D_{0}F(r,z)\beta^{\eta}
\left(\frac{R}{R_{0}}\right)^{\delta_0F(r,z)},
\end{equation}
where $D_0$ is the normalization at the reference rigidity $R_0=\SI{4}~$GV, $\beta=v/c$, and $\delta_0$ controls the rigidity dependence of diffusion. The factor $\beta^{\eta}$ accounts for low-energy corrections; in this work this low-energy correction is switched off, i.e., $\eta = 0$. The spatial modulation function $F(r,z)$ is defined as
\begin{equation}
F(r,z)=
\begin{cases}
g(r,z)+[1-g(r,z)]
\left(\frac{|z|}{\xi z_0}\right)^n,
& |z|\le \xi z_0, \\
1,
& |z|>\xi z_0 ,
\end{cases}
\end{equation}
with
\begin{equation}
g(r,z)=\frac{N_m}{1+f(r,z)} .
\end{equation}
Here, $N_m$ controls the normalization of the diffusion suppression, $\xi$ gives the fractional thickness of the inner halo, and $n$ controls the smoothness of the transition between the inner and outer zones. In this work, the spatial modulation of the diffusion coefficient is assumed to follow the large-scale Galactic source distribution, which we approximate using $f(r,z)=f_A(r,z)$.

We solve the transport equation using the numerical package DRAGON \citep{evoli2008cosmic}. The interstellar gas distribution, CO distribution, and secondary fluxes are calculated using the GALPROP reaction cross sections embedded in DRAGON \citep{evoli2008cosmic}. Solar modulation is included using the force-field approximation \citep{gleeson1968solar}. The key SDP parameters adopted in this work are summarized in Table~I.

\subsection{Data Fitting}

The data used in the fits fall into three groups. First, the LHAASO proton, helium and all-particle spectra, with 19, 19 and 20 data points respectively, all of which enter the fit; no subtraction of a possible extragalactic component is applied to the highest-energy bins. Second, the AMS-02 and DAMPE spectra of protons, helium, C, O, Ne, Mg, Si and Fe together with the B/C ratio, used only to fix the propagation parameters and the parameters of Type-A sources. Third, the LHAASO mean logarithmic mass$\langle\ln A\rangle$, 20 points, used solely to test the two prescriptions and not in any fit.

(1) Propagation parameters and Type-A sources. The B/C ratio and the AMS-02 and DAMPE spectra of protons, helium, C, O, Ne, Mg, Si and Fe are fitted jointly to determine the propagation parameters and, for each element, the relative abundance, the injection spectral index and the cutoff rigidity of Type-A sources. This is a calibration step: its purpose is to fix the composition of the model and the shape of the Type-A contribution, not to draw statistical conclusions. The resulting parameters are listed in Table II and are held fixed in all subsequent steps.}

(2) Proton spectrum. Using the LHAASO (QGSJET-II-04) proton spectrum, we determine the normalizations of the Type-A and Type-B components together with the injection spectral index and the cutoff rigidity of protons in Type-B sources — four free parameters for 19 data points, i.e. dof = 15. The spectral parameters of Type-A sources are held at the values obtained in step (1).

(3) Helium spectrum. The LHAASO (QGSJET-II-04) helium spectrum fixes the helium injection spectral index $\gamma_{He}$ of Type-B sources: one free parameter for 19 data points, dof = 18.

(4) All-particle spectrum. The LHAASO (QGSJET-II-04) all-particle spectrum determines the slope k in the (CD) prescription of Type-B sources, with $\gamma_{He}$ taken from step (3), and the uniform index $\gamma_{U}$ of the (U) prescription. Each prescription contains a single free parameter and is fitted to the same 20 data points, i.e. dof = 19 for both, so the two $\chi^2$ values are directly comparable.

(5) ⟨ln A⟩ test. The LHAASO (QGSJET-II-04) mean logarithmic mass is used to test the two prescriptions; ⟨ln A⟩ itself enters no fit.

(6) Hadronic interaction model. Steps (2)–(5) are repeated for the two LHAASO data sets obtained with EPOS-LHC and SIBYLL 2.3d. The propagation parameters and the Type-A parameters follow from the direct nuclear measurements of AMS-02 and DAMPE and are therefore independent of the hadronic interaction model, so neither is readjusted here; only steps (2)–(5) are repeated.

\begin{figure*}[]  
    \centering
   
      \begin{subfigure}[b]{0.45\textwidth}  
         \centering        
      \includegraphics[            
    width=\linewidth,            
    height=6.6cm,                  
     bb=0 0 500 400,              
]{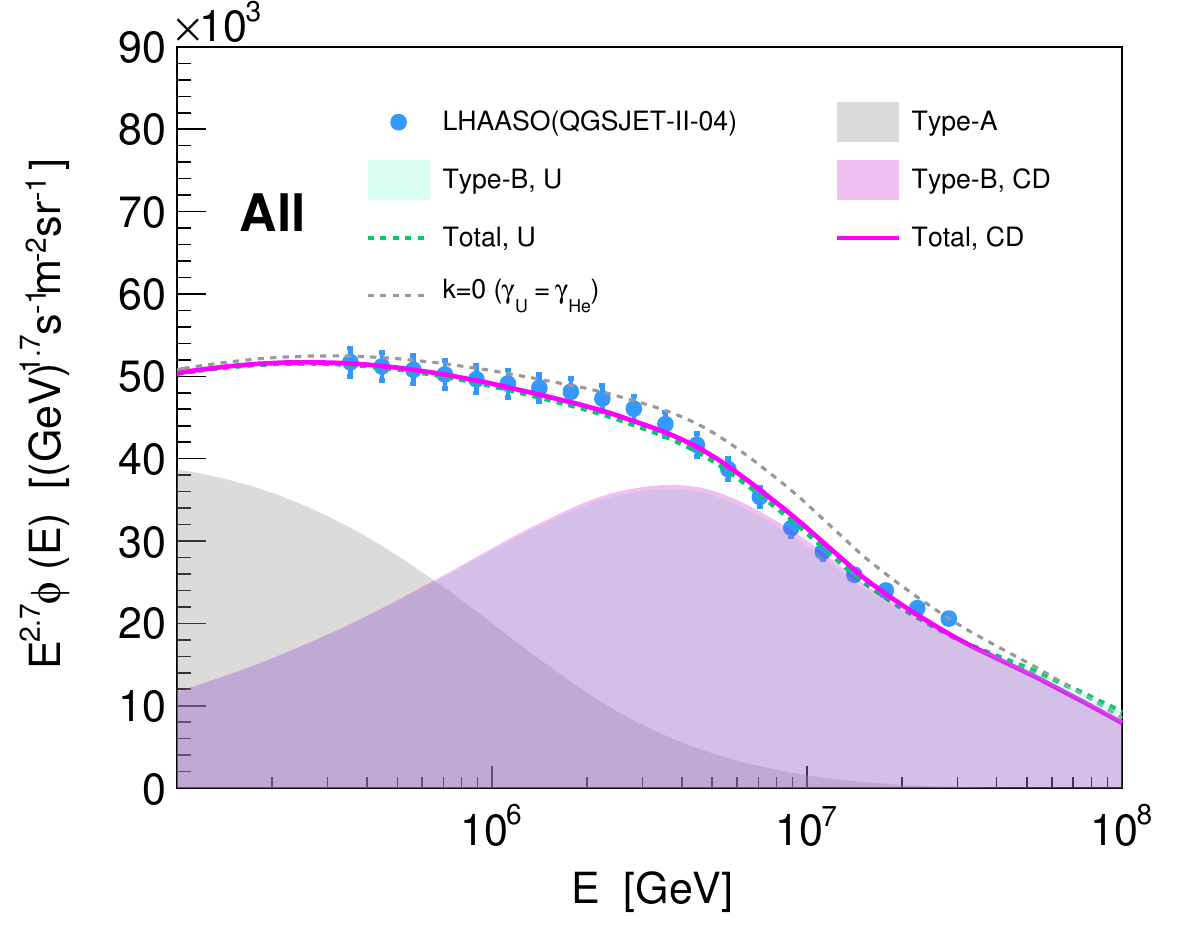}   
\label{fig:all}
     \end{subfigure}    
     \hfill    
      \begin{subfigure}[b]{0.45\textwidth}        
        \centering        
       \includegraphics[            
      width=\linewidth,            
    height=6.6cm,            
    bb=0 0 500 400,              
]{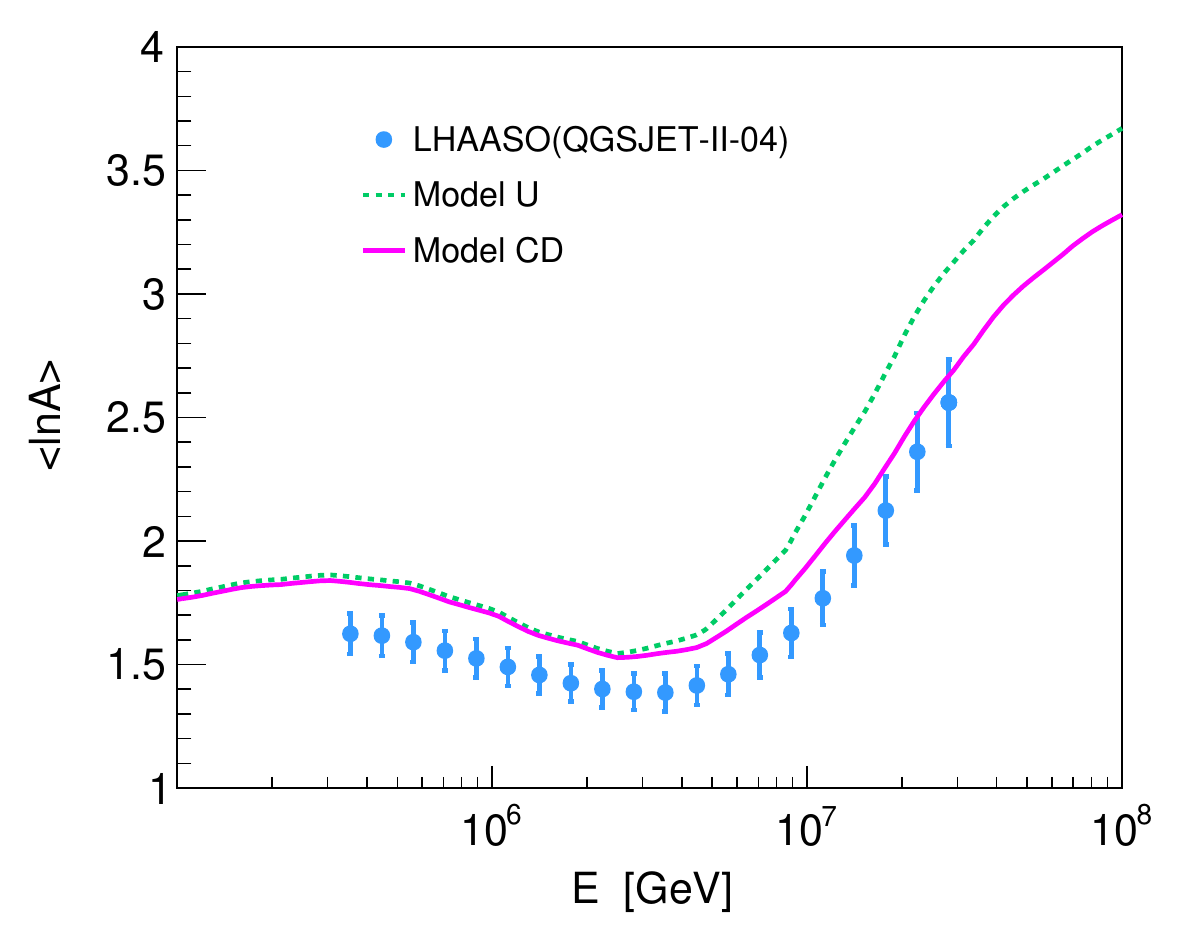}  
\label{fig:lna}
\end{subfigure}
\caption{(a) All-particle spectrum and (b) mean logarithmic mass $\langle\ln A\rangle$. Blue points denote the LHAASO\cite{2024PhRvL.132m1002C} measurements. In (a), the grey band is the contribution of Type-A sources, and the cyan and magenta bands those of Type-B sources under the (U) and (CD) descriptions; the cyan dashed and magenta solid curves are the corresponding totals, and the dark grey dotted curve is the case $k=0$. The vertical line in (b) marks 5~PeV; the cyan dashed and magenta solid curves are the (U) and (CD) predictions. All curves are for QGSJET-II-04.
}
    \label{fig:alllna}  
\end{figure*}

\begin{table*}[]
\caption{
\label{tab:table3}
Controlled comparison of the two descriptions of the heavy-element injection
index for the three hadronic interaction models. In both cases the index is
fixed by the all-particle spectrum alone, and the $\langle\ln A\rangle$ values
are predictions that enter no fit. Throughout,
$\Delta\chi^2\equiv\chi^2_{\rm U}-\chi^2_{\rm CD}$, so a negative value favours
the uniform index and a positive one the charge-dependent form.}
\begin{ruledtabular}
\begin{tabular}{l ccc ccc ccc}
& \multicolumn{3}{c}{Parameters} & \multicolumn{3}{c}{All-particle (dof $=19$)} & \multicolumn{3}{c}{$\langle\ln A\rangle$ (dof $=20$)} \\
\cline{2-4}\cline{5-7}\cline{8-10}
Model & $k\,[10^{-3}]$ & $\gamma_{\rm U}-\gamma_{\rm He}$ & $\gamma_{\rm CD}-\gamma_{\rm He}$ & $\chi^2_{\rm CD}$ & $\chi^2_{\rm U}$ & $\Delta\chi^2$ & $\chi^2_{\rm CD}$ & $\chi^2_{\rm U}$ & $\Delta\chi^2$ \\
\hline
QGSJET-II-04 & $2.62\pm0.16$ & 0.033 & 0.0629 & 16.48 & 15.68 & $-0.80$ & 85.65 & 213.41 & $+127.8$ \\
EPOS-LHC     & $2.48\pm0.17$ & 0.029 & 0.0595 & 25.10 & 22.52 & $-2.58$ & 73.71 & 165.76 & $+92.1$ \\
SIBYLL 2.3d  & $2.95\pm0.18$ & 0.034 & 0.0708 & 25.82 & 23.99 & $-1.83$ & 72.86 & 155.97 & $+83.1$ \\
\end{tabular}
\end{ruledtabular}
\begin{flushleft}
$a$The all-particle spectrum contains 20 data points and each description has
one free parameter ($k$ or $\gamma_{\rm U}$), hence dof $=19$. The
$\langle\ln A\rangle$ data contain 20 points and no fit parameter is adjusted
against them, hence dof $=20$.\\[2pt]
$b$$\gamma_{\rm CD}-\gamma_{\rm He}$ is evaluated at Fe, i.e.\ $24k$, and is
listed for comparison with $\gamma_{\rm U}-\gamma_{\rm He}$; it has no
independent error.\\[2pt]
$c$Errors on $k$ are statistical, obtained from the $\Delta\chi^2=1$ interval
of a single-parameter fit with all other parameters held fixed.\\[2pt]
$d$The $\chi^2$ values are not comparable between models, since each model
corresponds to a different set of reconstructed fluxes and uncertainties.
Only the differences within a row are meaningful, and only those are used in
this work.\\[2pt]
$e$Setting $k=0$ (heavy elements following helium exactly) raises
$\chi^2_{\rm CD}$ of the all-particle spectrum to 103.21, 350.31 and 538.77 for
the three models, i.e.\ $\Delta\chi^2\ge 87$ in the least restrictive case;
these values are not compared across models, for the reason given in $d$.
\end{flushleft}
 \label{tab:table3}
\end{table*}

\section{RESULTS}
\label{sec:results}
Throughout this section the measured spectra and the model curves are shown for the QGSJET-II-04 model only. The corresponding results for EPOS-LHC and SIBYLL 2.3d are quoted numerically and collected in Table III;  Figs. 1 and 4 are exceptions: the B/C ratio of Fig. 1 involves only the propagation setup and is therefore common to all three models, while Fig. 4 displays the three LHAASO data sets directly.

Figure~\ref{fig:bc} shows the B/C ratio, which is reproduced by the propagation parameters of step~(1). Figure~\ref{fig:phe} shows the proton and helium spectra. The proton spectrum [Fig.3(a)] yields cutoff rigidities $R_{\mathrm{cut},B}=4.6$, $4.6$ and $4.3~\mathrm{PV}$ with $\chi^{2}=16.76$, $14.55$ and $18.48$ for $\dof=15$, i.e.\ $\chi^{2}/\dof=1.12$, $0.97$ and $1.23$, in the \mbox{QGSJET-II-04}, \mbox{EPOS-LHC} and \mbox{SIBYLL~2.3d} models respectively. The helium spectrum [Fig.~\ref{fig:phe}(b)] fixes the helium
injection index of Type-B sources at $\gamma_{\mathrm{He}}=$2.105, 2.051 and 2.013, with $\chi^{2}=$ 6.72, 10.70 and 9.93 for $\dof=18$ ($\chi^2/dof$ = 0.37, 0.59 and 0.55). In all three cases the model describes the
measured spectra at the level expected from the quoted uncertainties.

With the indices of the heavy elements fixed by the all-particle spectrum alone, both descriptions reproduce it [Fig.~\ref{fig:alllna}]. For \mbox{QGSJET-II-04} the (CD) description gives $k=(2.62\pm0.16)\times10^{-3}$ with $\chi^{2}=16.48$ ($\dof=19$, $\chi^{2}/\dof=0.87$), and the (U) description gives $\gamma_{U}-\gamma_{\mathrm{He}}=0.033$ with $\chi^{2}=15.68$ ($\chi^{2}/\dof=0.83$); the two differ by $\Delta\chi^{2}\equiv\chi^{2}_{U}-\chi^{2}_{\mathrm{CD}}=-0.80$, the uniform index being marginally preferred. The other two models give the same picture: for \mbox{EPOS-LHC}, $k=(2.48\pm0.17)\times10^{-3}$ with $\chi^{2}=25.10$ against $\chi^{2}_{U}=22.52$ ($\Delta\chi^{2}=-2.58$); for \mbox{SIBYLL~2.3d}, $k=(2.95\pm0.18)\times10^{-3}$ with $\chi^{2}=25.82$ against $\chi^{2}_{U}=23.99$ ($\Delta\chi^{2}=-1.83$). All values are collected in Table~\ref{tab:table3}. In every case $|\Delta\chi^{2}|<3$, so the all-particle spectrum alone cannot discriminate between the two descriptions.

The three values of $k$ agree within their statistical errors: the pairwise differences are $0.60\sigma$ (\mbox{QGSJET--EPOS}), $1.38\sigma$ (\mbox{EPOS--SIBYLL}) and $1.90\sigma$ (\mbox{QGSJET--SIBYLL}). Averaging them gives $k=(2.7\pm0.1_{stat}\pm0.2_{model})\times10^{-3}$, and the same exercise on $\gamma_{U}-\gamma_{\mathrm{He}}$ gives $0.032\pm0.001\pm0.002$. 

Defining the spread as half the range divided by the mean, the spread across the three hadronic interaction models is $9\%$ for $k$ and $8\%$ for $\gamma_{U}-\gamma_{\mathrm{He}}$. We quote $k$  rather than$\gamma_{U}-\gamma_{\mathrm{He}}$  as the primary result because $k$ is the only quantity that can be compared directly with the two independent lower-energy inversions; $\gamma_{U}-\gamma_{\mathrm{He}}$ has no external reference of this kind.

Figure~\ref{fig:ka2k} places the three LHAASO constraints on a common footing with the low-energy determinations. Each of the three models gives a well-defined parabolic $\Delta\chi^{2}(k)$, with minima at $2.62$, $2.48$ and $2.95$ (in units of $10^{-3}$) and statistical widths of $0.16$, $0.17$ and $0.18$. The DAMPE determination, $2.8\pm0.5$, is shown in the same units: its minimum falls within the cluster of LHAASO minima, although its parabola is about three times wider. The AMS-02 determination, $4.6\pm0.9$, lies well
outside the plotted range; only its lower branch enters the frame, and by $k=6.0\times10^{-3}$ it has already reached $\Delta\chi^{2}=2.4$. The PeV measurement thus constrains $k$ roughly three times more tightly than DAMPE and five times more tightly than AMS-02, and places the minimum at the lower end of the range spanned by the two lower-energy determinations.

To check that a charge dependence is required at all, we repeat the fit with $k=0$, i.e.\ with the heavy elements following helium exactly. For \mbox{QGSJET-II-04} the $\chi^{2}$ of the all-particle spectrum
Fig.~\ref{fig:alllna}(a), dotted line] rises from $16.48$ to $103.21$, a deterioration of $\Delta\chi^{2}=86.7$. The other two data sets give larger values, $350.31$ and $538.77$, but since each model corresponds to a different set of reconstructed fluxes and uncertainties these numbers are not comparable with one another; we therefore quote only the least restrictive case, $\Delta\chi^{2}\ge87$. Since the $\chi^2/dof$/ of the proton and helium spectra are all below unity, the $\Delta\chi^2$ values quoted here should be regarded as lower bounds. The injection spectrum of the heavy elements must be softer than that of helium, and this conclusion holds for
all three models.

{\nolinenumbers

\begin{figure}
    \centering
    \includegraphics[width=1\linewidth]{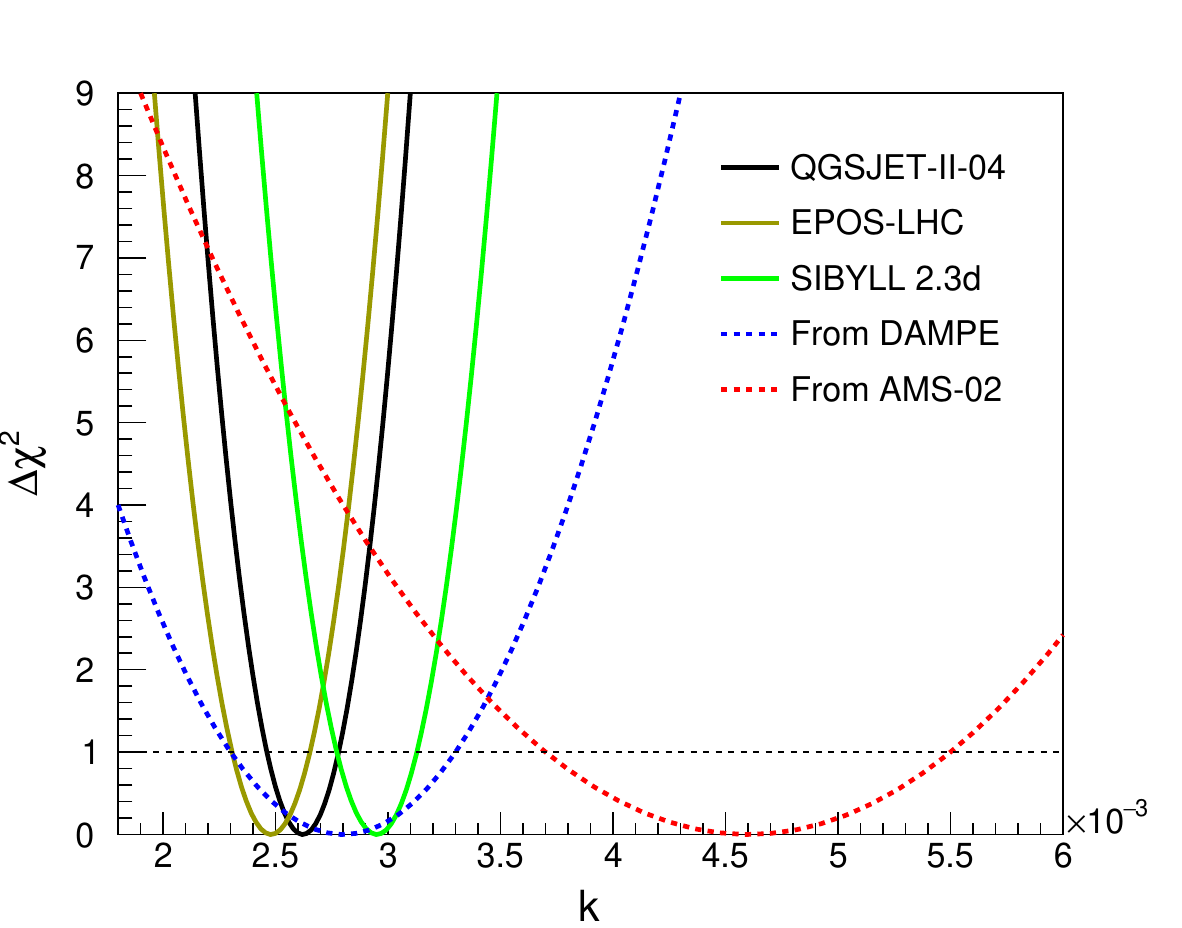}
    \caption{$\Delta\chi^2(k)$ for the three LHAASO data sets (QGSJET-II-04, EPOS-LHC, SIBYLL 2.3d), shown together with the determinations obtained from the AMS-02 and DAMPE data \citep{2026PhRvD.114d3028D} , the latter two converted to the same ordinate using their quoted uncertainties. The AMS-02 curve is truncated at $k = 6.0 × 10^{-3}$, where it has already reached $\Delta\chi^2 = 2.4$.}
    \label{fig:ka2k}
\end{figure}

\begin{figure}
    \centering
    \includegraphics[width=1\linewidth]{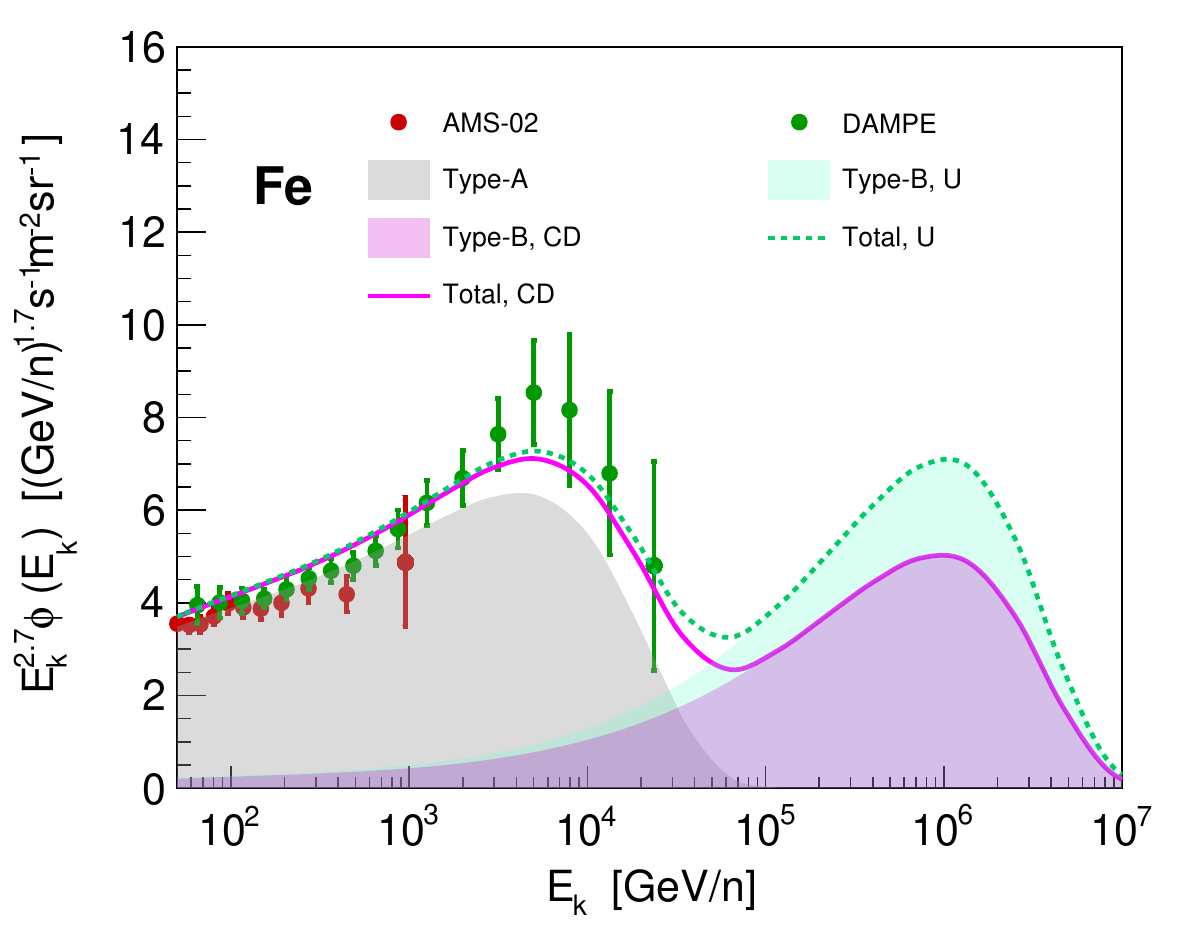}
    \caption{Predicted iron spectrum under the (U) (cyan dashed) and (CD) (magenta solid) descriptions, as a function of kinetic energy per nucleon. Red and green points denote the AMS-02 \cite{aguilar2021alpha,aguilar2023properties,aguilar2021properties,aguilar2021properties1,aguilar2020properties} and DAMPE\cite{2026Natur.653...52D} measurements. The grey band is the contribution of Type-A sources, and the cyan and magenta bands those of Type-B sources under the two descriptions. The two total curves differ by $30\%$ at 1.36~PeV/n; the EPOS-LHC and SIBYLL 2.3d models give $31\%$ and $35\%$, respectively, so the predicted separation depends only weakly on the interaction model. All curves are for QGSJET-II-04.
   }
    \label{fig:fe}
\end{figure}

\linenumbers
}

The mean logarithmic mass enters no fit at any stage, so its prediction is a genuine test [Fig. 3(b)]. Below about 5 PeV the two descriptions give nearly identical ⟨ln A⟩; above 5 PeV they separate systematically, the charge-dependent form predicting a lower ⟨ln A⟩. The reason is that above 5 PeV the proton contribution has dropped out and ⟨ln A⟩ is controlled by the shape of the heavy-nuclei spectrum: the uniform description makes the heavy elements softer than helium by only 0.033, whereas the charge-dependent one makes iron softer by 0.063, suppressing the heavy contribution at high energy (Fig. 5).

Compared with the LHAASO measurements, (U) gives $\chi^2_{⟨ln A⟩}$ = 213.41, 165.76 and 155.97 for the three models ($\chi^2/dof$ = 7.8–10.7 for $dof$ = 20). The (CD) description reduces these to 85.65, 73.71 and 72.86 ($\chi^2/dof$ = 3.6–4.3), corresponding to $\Delta\chi^2$ = 127.8, 92.1 and 83.1. The improvement is an order of magnitude larger than the differences found on the all-particle spectrum, and it goes in the opposite direction. It should be stressed that $\chi^2/dof$ = 3.6–4.3 is still far from unity: the description is not a good fit in absolute terms, and the comparison above is meaningful only as a relative one. The (CD) prediction is also markedly more stable across models, spanning 72.86–85.65 against 155.97–213.41 for (U), a factor of 4.5 in the range.

\section{Discussion}
\label{sec:discussion}
\subsection{Relation of $k$ to the lower-energy determinations}

Within the propagation model adopted in this work, the PeV data yield $k = (2.7 \pm 0.1 \pm 0.2)\times10^{-3}$, where the first uncertainty is statistical and the second reflects the spread among the three hadronic interaction models. This value is consistent with the determination based on DAMPE data, $(2.8\pm0.5)\times10^{-3}$, the two differing by $0.2\sigma$ once both uncertainties are taken into account, and it lies $2.1\sigma$ below the determination based on AMS-02 data, $(4.6\pm0.9)\times10^{-3}$. The three values order as $k_{\mathrm{AMS\text{-}02}} > k_{\mathrm{DAMPE}} \gtrsim k_{\mathrm{this\,work}}$, which would correspond to a slight decrease of $k$ with energy. With a significance of only $2.1\sigma$, however, this does not support any conclusion about an energy dependence, and we make no such claim. What the comparison does establish is the magnitude: over about three orders of magnitude in energy, $k$ remains within $(2.7\text{--}4.6)\times10^{-3}$, indicating that the charge dependence is not a property confined to the low-energy region.

\subsection{Scope of the $\langle\ln A\rangle$ test}

The charge-dependent description lowers $\chi^{2}_{\langle\ln A\rangle}$ by $83.1$--$127.8$, but $\chi^{2}/\dof$ remains $3.6$--$4.3$; in absolute terms this is not a good fit, and we make no such claim. Two considerations delimit what can be inferred. First, $k$ is fixed by the all-particle spectrum and
$\langle\ln A\rangle$ enters no fit, so that the comparison here is one between a model prediction and the data, not between two fitted curves. Second, $\langle\ln A\rangle$ is far more sensitive than the all-particle
spectrum to the details of how the composition is treated, namely the abundances, the cutoff rigidities and the propagation of the heavy nuclei, all of which are held fixed in this work. The improvement is therefore best read as evidence that a charge dependence is present, not as a demonstration that the composition model is complete.

One technical point deserves emphasis: $\chi^{2}$ values obtained with different hadronic interaction models are not comparable with one another, since each model corresponds to a different set of reconstructed fluxes and uncertainties. All comparisons between models in this paper are therefore made within a single model; across models we compare only the inferred parameters, together with the sign and magnitude of $\Delta\chi^{2}$.

\subsection{Model independence of the iron prediction}

\newcommand{\Eref}{100~\mathrm{GeV}/n}   

The heavy-element injection spectra are normalized at a reference energy $\Eref$, a normalization shared by both prescriptions, so that the iron spectra they predict separate at higher energies. Taking the flux predicted with the uniform index as the denominator, that is, defining the relative difference as $(I_{U}-I_{\mathrm{CD}})/I_{U}$, the two differ at $1.36~\mathrm{PeV}/n$ by $30\%$ for QGSJET-II-04, $31\%$ for EPOS-LHC and $35\%$ for SIBYLL 2.3d, a spread of about five percentage points. The separation is governed by the combination $24k-\Delta\gamma_{U}$, with $\Delta\gamma_{U}\equiv\gamma_{U}-\gamma_{\mathrm{He}}$, for which the three models give 0.0299, 0.0307 and 0.0371; defined as half the range divided by the mean — the same definition used above for $k$ and  $\Delta\gamma_{U}$ — its variation among the models is $11\%$. The prediction is therefore appreciably less model-dependent than $\Delta\chi^{2}_{\langle\ln A\rangle}$, which varies by $21\%$ across the same three models.

Two remarks are in order. First, the computed separations exceed the estimate obtained from the power law $(E/E_0)^{-\Delta}$ by about $8\%$, because the observed spectra at the normalization energy receive contributions from higher injection energies through energy losses, so that the two calculated curves cross below the normalization energy; this offset is common to all three models and therefore does not affect the comparison between them. Second, a determination of the iron flux at the PeV scale with an accuracy of order $10\%$ would discriminate between the two descriptions at about $3\sigma$, without relying on $\langle\ln A\rangle$, and with systematic uncertainties independent of those dominating the present analysis.


Four points deserve comment. (i) The systematic uncertainty on $k$ includes only the spread among the hadronic interaction models; the propagation parameters are held at the values of step~(1) and their uncertainties are not propagated, so $\pm0.2\times10^{-3}$ should be regarded as a lower bound on the model error. (ii) The elemental abundances are fixed throughout, and their uncertainties are likewise not propagated. (iii) No subtraction of a possible extragalactic component is applied to the highest-energy bins of the all-particle spectrum. (iv) The $\chi^{2}/\dof$ of $\langle\ln A\rangle$ is well above unity, indicating that the treatment of the composition remains incomplete. None of these points affects the central
comparison of this paper, which contrasts the two descriptions within a single model and on the same data set, but they should be borne in mind when $k$ is quoted as a physical quantity.

\section{Conclusions}
\label{sec:conclusion}

Using the LHAASO proton, helium and all-particle spectra, we have examined whether the charge dependence of the cosmic-ray injection spectra persists into the knee region, we have determined its slope independently in that region, and we have used the mean logarithmic mass $\langle\ln A\rangle$, which enters no fit, to discriminate between the two descriptions. Our main conclusions are as follows.

\begin{enumerate}[label=(\arabic*)]

\item The injection spectra of the heavy elements must be softer than that of helium. Setting $k=0$, that is, assigning to all heavy elements the helium injection index, raises the $\chi^{2}$ of the all-particle spectrum by at least $87$ in all three hadronic interaction models without exception. We note that $k=0$ is not the uniform-index prescription itself, but the constrained case in which its index is forced to equal
$\gamma_{\mathrm{He}}$; with $\gamma_{U}$ left free the uniform prescription fits well ($\chi^{2}_{U}=15.68$), so that the two statements are not in conflict.

\item The form of the charge dependence is decided by $\langle\ln A\rangle$. In the all-particle spectrum the uniform index and the linear charge dependence cannot be distinguished ($|\Delta\chi^{2}|=0.80$--$2.58$), whereas with the charge-dependent form the $\chi^{2}$ of $\langle\ln A\rangle$ is lowered by $83$--$128$. This
discrimination comes mainly from above $5~\mathrm{PeV}$, where the proton contribution drops markedly and $\langle\ln A\rangle$ is governed by the spectral shape of the heavy nuclei. Since $\langle\ln A\rangle$ enters no fit, the result is a blind prediction.

\item The slope is $k=(2.7\pm0.1\pm0.2)\times10^{-3}$. It agrees with the lower-energy determination from DAMPE ($0.2\sigma$) and lies $2.1\sigma$ below that from AMS-02, and there is as yet no evidence for a significant energy dependence. 
The spread of k among the three models is $9\%$, so that the value we quote is insensitive to the choice of hadronic interaction model.

\end{enumerate}
In summary, the charge dependence of the injection spectra holds near the knee. 
The two prescriptions predict iron fluxes that differ by about $30\%$ at $1.36~\mathrm{PeV}/n$, a prediction that composition measurements with LHAASO can test directly, a precision of order $10\%$ already giving a discrimination at about $3\sigma$


\begin{acknowledgments}
The authors thank Lin Nie, Kun Fang, and others for their substantial assistance and valuable suggestions in the completion of this work. This work was financially supported by the National Key R\&D Program of China (Grant No. 2025SKA0110103); the National Natural Science Foundation of China (Grants No. 12333006, 12275279, 12373105, and 12320101005); the Hebei Province Graduate Student Innovation Project (Grant No. CXZZBS2026083); the Open Research Fund of the Key Laboratory of Cosmic Rays (Xizang University), Ministry of Education (Grant No. 00061411/008/KLCR2026005); and the Doctoral Innovation Project of Tangshan University (Grant No. 2025065ZB).

\end{acknowledgments}

\bibliographystyle{unsrt_update}
\bibliography{apssamp}
\nolinenumbers
\end{document}